\documentclass[prl, twocolumn, superscriptaddress]{revtex4}
\usepackage{graphicx,color}
\usepackage{amssymb}
\usepackage{amsmath}
\usepackage{bm}
\usepackage[colorlinks=true,linkcolor=blue,urlcolor=blue,citecolor=green]{hyperref}
\usepackage{tabularx}
\usepackage{multirow}
\usepackage{braket}
\usepackage{xcolor}
\usepackage{gensymb}
\usepackage{amsmath,amssymb}

\begin{document}

\title{Nonlinear Hall Response without Quantum Geometry}

\author{Tianrun Lan}\thanks{These authors contributed equally to this work.}
\affiliation{Department of Physics, Cavendish Laboratory, University of Cambridge, Cambridge CB3 0US, United Kingdom}
\affiliation{State Key Laboratory of Quantum Functional Materials, School of Physical Science and Technology, ShanghaiTech University, Shanghai 201210, China}

\author{Zhen-Bo Qi}\thanks{These authors contributed equally to this work.}
\affiliation{State Key Laboratory of Quantum Functional Materials, School of Physical Science and Technology, ShanghaiTech University, Shanghai 201210, China}

\author{Xin-Zhi Li}
\affiliation{State Key Laboratory of Quantum Functional Materials, School of Physical Science and Technology, ShanghaiTech University, Shanghai 201210, China}

\author{Wen-Yu He}\thanks{hewy@shanghaitech.edu.cn}
\affiliation{State Key Laboratory of Quantum Functional Materials, School of Physical Science and Technology, ShanghaiTech University, Shanghai 201210, China}
\affiliation{\mbox{ShanghaiTech Laboratory for Topological Physics, ShanghaiTech University, Shanghai 201210, China}}

\date{\today}
\pacs{}

\begin{abstract}
The nonlinear Hall response is widely understood to originate from electronic quantum geometry in crystalline materials. Here, we demonstrate that a robust nonlinear Hall polarization response can instead emerge purely from classical dynamics, governed entirely by spatial symmetry breaking. By solving a generalized Lorentz oscillator model in an anharmonic, inversion-asymmetric potential, we show that the local symmetry breaking acts as an effective force that directly drives the transverse motion of bound classical electrons. This transverse motion induces both second harmonic generation and rectification, manifesting precisely as the second order Hall polarization response. We further simulate the classical electron's real-time dynamics under driving fields along different in-plane directions and confirm the anti-symmetric feature of the second order Hall polarization response. By establishing a classical scenario of the nonlinear Hall response via the generalized Lorentz oscillator model, our work broadens the scope of this phenomenon from quantum materials to macroscopic classical systems, providing new avenues for the design of advanced electronic and optoelectronic devices.
\end{abstract}

\maketitle

\emph{Introduction}.--- The nonlinear Hall response describes a transverse current or polarization response that scales nonlinearly with an applied electric field~\cite{Intisodeman, QiongMa, Fai, Xie, Benfatto, Wenyu02, NPark, Mario2}. Owing to its prospective device applications~\cite{Liang, Liang02, Liang03, HuaJiang, Shiraishi, Lindenberg} and deep connection to quantum geometry~\cite{Intisodeman,Wenyu02, NPark, QianNiu, DXiao, SAYang, Binghai, Agarwal, Wenyu01, Schnyder}, this effect has garnered intense interest in recent years~\cite{QiongMa, Fai, HYang, Yugui, Meizhen, Loh, ZMao, NingWang, Changgan, Makushko, Anyuan, NWang}. In crystalline materials, the intrinsic nonlinear Hall current response is widely understood to originate from the Berry curvature dipole~\cite{Intisodeman} and the quantum metric dipole~\cite{QianNiu, DXiao, SAYang, Binghai, Agarwal}. This quantum geometric paradigm has since been generalized to analogous nonlinear Hall polarization responses~\cite{Benfatto, Wenyu02, NPark}, establishing the nonlinear Hall response as a powerful probe of electronic quantum geometry~\cite{Anyuan, NWang, ZhiminLiao, Deshmukh, Pablo, JieunLee, HongtaoYuan, LiangWu, Soavi}.

However, prior to invoking any quantum geometric description, symmetry considerations must take precedence, as breaking specific crystal symmetries is a strict prerequisite for a nonvanishing nonlinear Hall response~\cite{Wenyu02, HaizhouLu, Nandy}. Experimentally, investigations of nonlinear Hall responses in two-dimensional materials have focused predominantly on systems with broken inversion symmetry and a net electric polarization~\cite{QiongMa, Fai, Loh, Anyuan, NWang, Pablo, ZhiminLiao, JieunLee}. This fundamental priority of crystal symmetry constraints over quantum geometry naturally prompts an essential question: if a system satisfies the requisite symmetry conditions but possesses trivial quantum geometry, can a nonlinear Hall response still emerge?

\begin{figure}[b]
    \centering
    \includegraphics[width=\columnwidth]{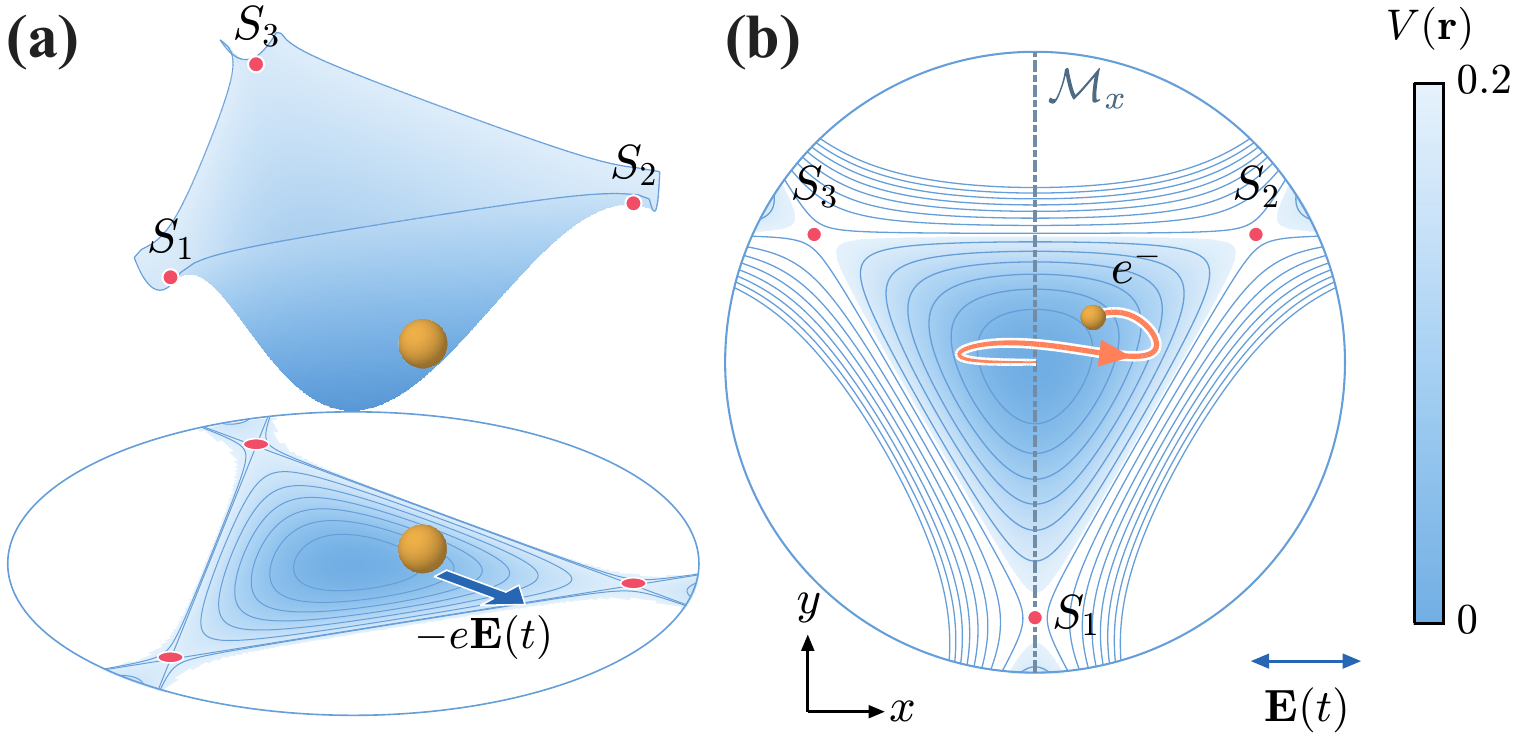}
    \caption{Inversion-asymmetric potential of the generalized Lorentz oscillator model. (a) Shape of the potential $V(x,y)$ in Eq.~\ref{V-xy}. $S_1$, $S_2$ and $S_3$ denote the three saddle points that define the critical escape energy $E_{\textrm{c}}$. (b) Equipotential contours of $V(x,y)$ and a schematic trajectory (orange curve) illuminating the initial transient motion of a classical electron driven by an $x$-directed electric field $\bm{E}\left(t\right)$. Although the driving field is applied purely along the $x$-direction, the restoring force $-\nabla V\left(x,y\right)$ from the inversion-asymmetric potential distorts the electron's trajectory. Consequently, a classical electron starting from rest at the origin acquires a transverse motion, as indicated by the transient orbit, which subsequently evolves into a steady-state Lissajous-like orbit. Here, the vertical dashed line denotes the mirror line $\mathcal{M}_x$ ($x\to-x$).}
    \label{fig1}
\end{figure}

In this work, we answer this question affirmatively by demonstrating that classical Lorentz oscillators in an inversion-asymmetric potential exhibit a robust nonlinear Hall polarization response. The Lorentz oscillator model describes how electrons bound in a confining potential respond to an external driving electric field~\cite{Lorentz, Boyd}. Because electrons are treated as classical charged particles governed by the classical equation of motion, this framework inherently precludes quantum geometry. In the standard Lorentz oscillator model, the confining potential is harmonic and preserves spatial inversion symmetry~\cite{Lorentz, Boyd}. Here, we incorporate an anharmonic, inversion-asymmetric potential of the form $\lambda\left(y^3-3x^2y\right)$ into the Lorentz oscillator model and find that this spatial symmetry breaking directly drives \emph{second harmonic generation} (SHG) as well as \emph{rectification} in the transverse direction. This demonstrates that such a nonlinear Hall polarization response can emerge purely from classical dynamics without quantum geometry.

To elucidate how the nonlinear Hall polarization response emerges from classical dynamics, we formulate the equations of motion for anharmonic Lorentz oscillators in an inversion-asymmetric potential shown in Fig.~\ref{fig1}(a). By solving the coupled nonlinear differential equations perturbatively, we find that the anharmonicity induced by symmetry breaking acts as an effective driving force that generates the transverse motion (Fig.~\ref{fig1}(b)). Specifically, the motion of charged particles transverse to the external driving electric field yields both SHG and rectification, which correspond exactly to the second order Hall polarization response~\cite{Wenyu02, NPark}. Our numerical simulations further validate these perturbative results, demonstrating that this second order Hall polarization response is manifested by the oscillator's distinct steady-state oscillations under driving fields along two different directions (a purely $x$-directed drive versus a 45$^{\circ}$ oblique drive). Finally, we show that incorporating quantum tunneling into the second order transverse dynamics of classical electrons yields a compelling alternative physical picture for the nonlinear current response, one that fundamentally reshapes the prevailing quantum geometric paradigm.

\emph{Anharmonic Lorentz oscillators in an inversion-asymmetric potential}.--- Our anharmonic Lorentz oscillator model considers the classical dynamics of an electron with mass $m$ and charge $-e$ confined in a two-dimensional potential of the form
\begin{align}\label{V-xy}
V\left(x,y\right)=\frac{1}{2}m\omega_0^2\left(x^2+y^2\right)+\lambda\left(y^3-3x^2y\right),
\end{align}
where $\omega_0$ denotes the harmonic resonance frequency and $\lambda$ parametrizes the inversion symmetry breaking. Under an external driving electric field $\bm{E}\left(t\right)$, the dynamics of the electron are governed by Newton's equation of motion, $\bm{F}=m\ddot{\bm{r}}$. To account for frictional drag and microscopic scattering, we introduce phenomenological damping rates $\gamma_x$ and $\gamma_y$, which are generally anisotropic along the $x$ and $y$ directions. Evaluating the total force $\bm{F}$ as the sum of the restoring force $-\nabla V\left(x,y\right)$, the electric driving force and the damping force, we obtain the following coupled nonlinear differential equations:
\begin{align}\label{Eq-X01}
 \ddot{x}+\gamma_x\dot{x}+\omega_0^2x=&-\frac{e}{m}E_x\left(t\right)+\frac{6\lambda}{m}xy,\\\label{Eq-Y01}
\ddot{y}+\gamma_y\dot{y}+\omega_0^2y=&-\frac{e}{m}E_y\left(t\right)+\frac{3\lambda}{m}\left(x^2-y^2\right).
\end{align}
Crucially, the anisotropic damping rates $\left(\gamma_x\neq\gamma_y\right)$ explicitly break the original threefold rotational symmetry of $V\left(x,y\right)$ while preserving the mirror symmetry $x\rightarrow-x$. As a result, the overall symmetry of the dynamical system is reduced to the C$_{1v}$ point group. Notably, it has been well established that a nonvanishing nonlinear Hall response is symmetry-allowed in such a C$_{1v}$ system~\cite{Intisodeman, Wenyu02, HaizhouLu}.

To explore the nonlinear Hall polarization response in this system, we first solve the differential equations in Eqs.~\ref{Eq-X01} and \ref{Eq-Y01} perturbatively. We note that the potential $V\left(x,y\right)$ has three saddle points. As illustrated in Fig.~\ref{fig1}(a), the potential energy at the saddle points defines the critical escape energy $E_{\textrm{c}}=\frac{m^3\omega_0^6}{54\lambda^2}$: for a classical particle with an energy well below $E_{\textrm{c}}$, the motion is tightly confined near the potential minimum at the origin. Consequently, the dynamics of the particle are dominated by the harmonic restoring force, while the anharmonic force arising from $\lambda\left(y^3-3x^2y\right)$ can be treated as a perturbation. 

The perturbative approach to solve Eqs.~\ref{Eq-X01} and \ref{Eq-Y01} follows the same spirit as Rayleigh-Schr\"odinger perturbation theory~\cite{Boyd}. By attaching a bookkeeping parameter $\eta$ to the external driving electric field $\bm{E}\left(t\right)$, we expand the electron's displacement as a power series in $\eta$: $\bm{r}\left(t\right)=\sum^\infty_{\nu=1}\eta^\nu\bm{r}^{\left(\nu\right)}\left(t\right)$. Substituting this expansion back into Eqs.~\ref{Eq-X01} and \ref{Eq-Y01}, and equating terms of the same order in $\eta$, we systematically decouple the intractable differential equations into a hierarchy of solvable linear equations (see the End Matter for more details). After evaluating $\bm{r}^{\left(\nu\right)}\left(t\right)$ order by order, we can obtain the physical displacement $\bm{r}\left(t\right)$ by setting $\eta=1$ at the end of the calculation.

Evaluating the first order terms in $\eta$, we obtain the differential equations for $\bm{r}^{\left(1\right)}\left(t\right)$. The equations are identical to Eqs.~\ref{Eq-X01} and \ref{Eq-Y01}, but with $\lambda=0$, which correspond to the standard Lorentz oscillator model with anisotropic damping. Given a linearly polarized monochromatic driving field $\bm{E}\left(t\right)=\bm{E}e^{-i\omega t}+c.c.$ (where $c.c.$ denotes the complex conjugate), the steady solution is found to take the form $\bm{r}^{\left(1\right)}\left(t\right)=\bm{r}_1\left(\omega\right)e^{-i\omega t}+c.c.$ with $\bm{r}_1\left(\omega\right)=-\frac{e}{m}\left(\frac{E_x}{D_x\left(\omega\right)},\frac{E_y}{D_y\left(\omega\right)}\right)$. Here, $D_i\left(\omega\right)$ with $i=x,y$ denotes the Lorentz denominator~\cite{Boyd}
\begin{align}
D_i\left(\omega\right)=\omega_0^2-\omega^2-i\gamma_i\omega.
\end{align}
Substituting $\bm{r}^{\left(1\right)}\left(t\right)$ back into the original differential equations (Eqs.~\ref{Eq-X01} and \ref{Eq-Y01}) and collecting the $\eta^2$ terms, we obtain the effective equations of motion for $\bm{r}^{\left(2\right)}\left(t\right)$:
\begin{align}\label{Eq-X02}
\ddot{x}^{\left(2\right)}+\gamma_x\dot{x}^{\left(2\right)}+\omega_0^2x^{\left(2\right)}=&\frac{6\lambda}{m}x^{\left(1\right)}\left(t\right)y^{\left(1\right)}\left(t\right),\\\label{Eq-Y02}
\ddot{y}^{\left(2\right)}+\gamma_y\dot{y}^{\left(2\right)}+\omega_0^2y^{\left(2\right)}=&\frac{3\lambda}{m}\left\{\left[x^{\left(1\right)}\left(t\right)\right]^2-\left[y^{\left(1\right)}\left(t\right)\right]^2\right\}.
\end{align}
Notably, the external driving field $\bm{E}\left(t\right)$ does not appear directly in these second order equations. Instead, the first order displacement $\bm{r}^{\left(1\right)}\left(t\right)$ couples to the anharmonic, inversion-asymmetric potential $\lambda\left(y^3-3x^2y\right)$, generating an effective force term on the right-hand side of Eqs.~\ref{Eq-X02} and \ref{Eq-Y02}. This effective force inherently contains both a time-independent term and a dynamical term oscillating at the second harmonic frequency, exclusively driving the second order dynamics.

Guided by the frequency components of the effective driving force, we take the ansatz $\bm{r}^{\left(2\right)}\left(t\right)=\left[\bm{r}_2\left(2\omega\right)e^{-i2\omega t}+c.c.\right]+\bm{r}_2\left(0\right)$. Substituting the ansatz back into Eqs.~\ref{Eq-X02} and \ref{Eq-Y02} and separating the frequency components, we analytically determine the Fourier coefficients of $\bm{r}^{\left(2\right)}\left(t\right)$. The SHG displacement components evaluate to 
\begin{align}\label{X-2nd-001}
x_2\left(2\omega\right)=&\frac{6\lambda e^2}{m^3D_x\left(2\omega\right)}\frac{E_xE_y}{D_x\left(\omega\right)D_y\left(\omega\right)},\\\label{Y-2nd-001}
y_2\left(2\omega\right)=&\frac{3\lambda e^2}{m^3D_y\left(2\omega\right)}\left\{\frac{E_x^2}{\left[D_x\left(\omega\right)\right]^2}-\frac{E_y^2}{\left[D_y\left(\omega\right)\right]^2}\right\},
\end{align}
while the rectification components are given by 
\begin{align}\label{X-0th-001}
x_2\left(0\right)=&\frac{6\lambda e^2}{m^3D_x\left(0\right)}\left[\frac{E_xE_y^\ast}{D_x\left(\omega\right)D_y\left(-\omega\right)}+\frac{E_x^\ast E_y}{D_x\left(-\omega\right)D_y\left(\omega\right)}\right],\\\label{Y-0th-001}
y_2\left(0\right)=&\frac{6\lambda e^2}{m^3D_y\left(0\right)}\left[\frac{|E_x|^2}{D_x\left(\omega\right)D_x\left(-\omega\right)}-\frac{|E_y|^2}{D_y\left(\omega\right)D_y\left(-\omega\right)}\right].
\end{align}
Crucially, this perturbative approach to obtain $\bm{r}^{\left(2\right)}\left(t\right)$ can be systematically extended to evaluate $\bm{r}^{\left(\nu\right)}\left(t\right)$ at any arbitrary order. Here, Eqs.~\ref{X-2nd-001}--\ref{Y-0th-001} explicitly demonstrate that a particle in the potential $V\left(x,y\right)$ exhibits a robust second order response to the driving field $\bm{E}\left(t\right)=\bm{E}e^{-i\omega t}+ c.c.$

Microscopically, the displacement of a charged particle from its equilibrium position induces an electric dipole moment. In a macroscopic system where the number density of electrons is $n$, the corresponding electric polarization is given by $\bm{P}\left(t\right)=-ne\bm{r}\left(t\right)$. Consequently, substituting our perturbative solutions for $\bm{r}^{\left(\nu\right)}\left(t\right)$ systematically yields the $\nu$th order polarization susceptibility. At the first order, we recover the linear susceptibility of the standard Lorentz oscillator model with anisotropic damping, $\chi_{ij}\left(\omega\right)=\frac{ne^2}{\epsilon_0m}\frac{1}{D_i\left(\omega\right)}\delta_{ij}$ (with $i=x,y$, $\delta_{ij}$ being the Kronecker delta function, and $\epsilon_0$ denoting the vacuum permittivity). At the second order, evaluating $\bm{r}^{\left(2\right)}\left(t\right)$ yields all tensor elements of the second order susceptibility for both second harmonic generation [$\chi_{ijk}\left(2\omega;\omega,\omega\right)$] and rectification [$\chi_{ijk}\left(0;\omega,-\omega\right)$] (see the End Matter for more details). However, extracting the second order Hall response from these general tensors requires a dedicated symmetry-based decomposition~\cite{Wenyu02, Souza}.

\emph{Classical nonlinear Hall polarization response}.--- Given the second order susceptibilities $\chi_{ijk}\left(2\omega;\omega,\omega\right)$ and $\chi_{ijk}\left(0;\omega,-\omega\right)$, the Hall response has been shown to arise fundamentally from the non-commutativity between the output index $i$ and the input indices $j$ and $k$~\cite{Intisodeman, Anyuan, Wenyu02, Nandy, Souza, Suyang2}. This is consistent with the transverse nature of the Hall response. For SHG, the anti-symmetric part of $\chi_{ijk}\left(2\omega;\omega,\omega\right)$ under the exchange of $i$ with $j$ and $k$ directly gives the Hall component, so the SHG Hall susceptibility is constructed as $\chi_{\perp,ijk}\left(2\omega\right)=\frac{1}{3}\left[2\chi_{ijk}\left(2\omega;\omega,\omega\right)-\chi_{jik}\left(2\omega;\omega,\omega\right)-\chi_{kji}\left(2\omega;\omega,\omega\right)\right]$~\cite{Wenyu02, Souza}. For rectification, because the driving electric field $\bm{E}\left(t\right)$ is considered to be linearly polarized, the rectification tensor needs to be first symmetrized as $\chi_{\textrm{L},ijk}=\frac{1}{2}\left[\chi_{ijk}\left(0;\omega,-\omega\right)+\chi_{ikj}\left(0;\omega,-\omega\right)\right]$. Then the transverse Hall rectification susceptibility is analogously extracted via anti-symmetrization: $\chi_{\perp,ijk}\left(0\right)=\frac{1}{3}\left[2\chi_{\textrm{L},ijk}-\chi_{\textrm{L},jik}-\chi_{\textrm{L},kji}\right]$. Applying these anti-symmetrization procedures to the second order susceptibilities derived from our perturbative approach, we arrive at the second order Hall response of the polarization, which takes the vectorial forms
\begin{align}\label{P-2-omega}
\bm{P}_{\perp}\left(2\omega\right)=&\frac{2ne^3\lambda}{m^3}\left[\bm{p}\left(\omega\right)\cdot\bm{E}\right]\left[\bm{\Omega}\left(2\omega;\omega\right)\times\bm{E}\right],\\\label{P-0-omega}
\bm{P}_{\textrm{L},\perp}\left(0\right)=&\frac{2ne^3\lambda}{m^3}\left[\bm{p}\left(\omega\right)\cdot\bm{E}\right]\left[\bm{\Omega}\left(0;-\omega\right)\times\bm{E}^\ast\right]+ c.c.
\end{align}
Here, we have defined a polar vector $\bm{p}\left(\omega\right)=\left(\frac{1}{D_x\left(\omega\right)},0,0\right)$ and a Berry curvature-like pseudo-vector $\bm{\Omega}\left(\omega;\omega'\right)=\left(\frac{1}{D_x\left(\omega\right)},\frac{1}{D_y\left(\omega\right)},0\right)\times\left(\frac{1}{D_x\left(\omega'\right)},\frac{1}{D_y\left(\omega'\right)},0\right)$. As dictated by the cross-product structure in Eqs.~\ref{P-2-omega} and \ref{P-0-omega}, the second order polarization response is strictly perpendicular to the driving electric field. 

The essential features of the nonlinear Hall polarization response in a C$_{1v}$ system are elegantly captured by Eqs.~\ref{P-2-omega} and \ref{P-0-omega}. Because the defined polar vector $\bm{p}\left(\omega\right)$ is perpendicular to the mirror line ($y$-axis), the nonlinear Hall polarization response is seen to maximize (vanish) when the driving electric field is applied perpendicular (parallel) to the mirror line. The pseudo-vector $\bm{\Omega}\left(\omega;\omega'\right)$ serves as a classical analogue to the Berry curvature. Combined with $\bm{p}\left(\omega\right)$, the direct product $\bm{p}\otimes\bm{\Omega}$ forms a rank-2 pseudotensor that plays exactly the same physical role as the Berry curvature dipole~\cite{Intisodeman}. As both $\bm{p}\left(\omega\right)$ and $\bm{\Omega}\left(\omega;\omega'\right)$ stem entirely from classical dynamics, we refer to such transverse polarization phenomena (Eqs.~\ref{P-2-omega} and \ref{P-0-omega}) as the classical nonlinear Hall polarization response. Physically, the perturbative solution to our generalized Lorentz oscillator model demonstrates that the transverse Hall polarization response at nonlinear order does not necessitate the complex quantum geometry of Bloch states, but can emerge from classical dynamics subject to spatial symmetry breaking.

\begin{figure}[t]
    \centering
    \includegraphics[width=\columnwidth]{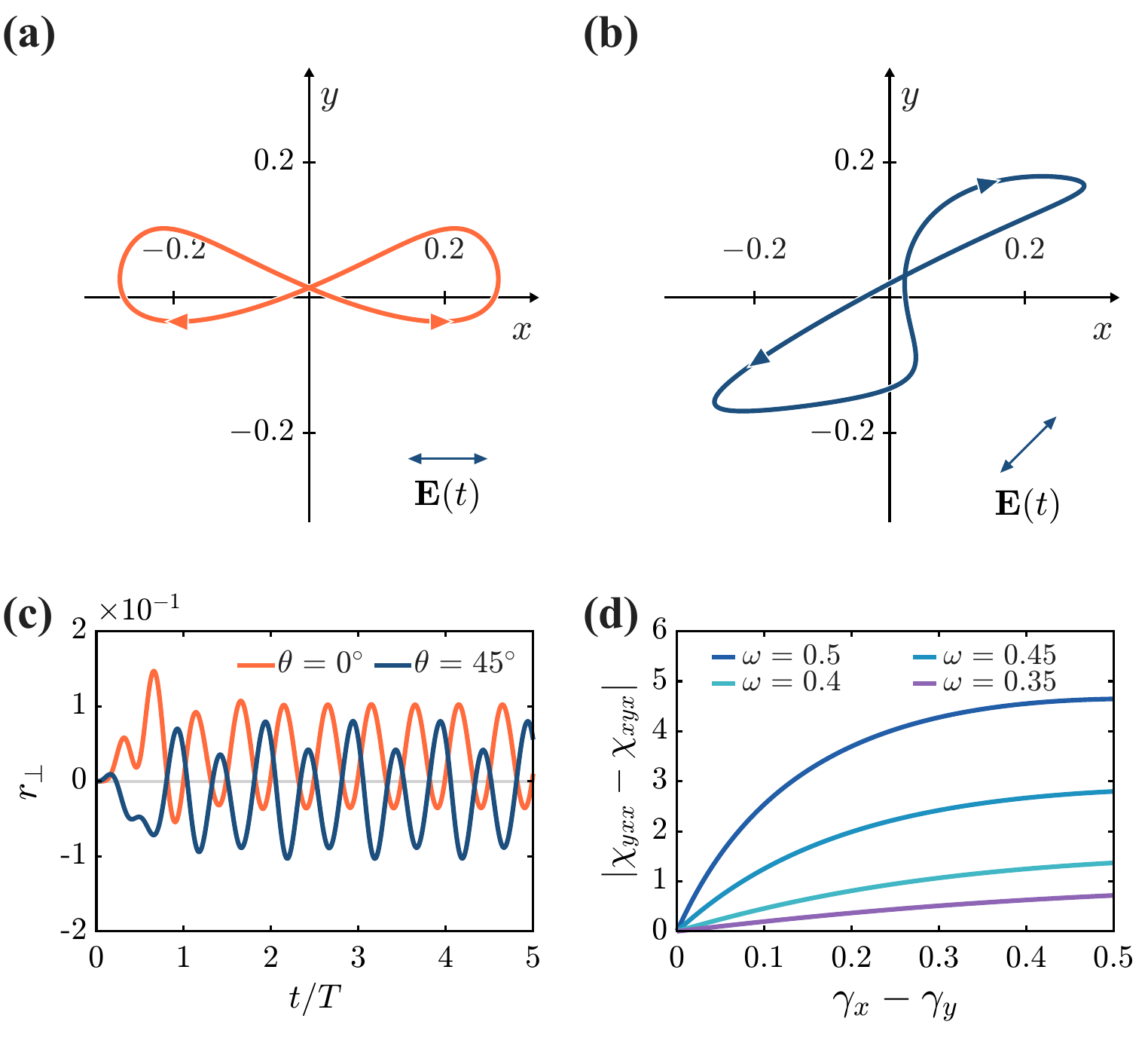}
    \caption{Real-time dynamics of the classical electron obtained by numerically solving the coupled differential equations in Eqs.~\ref{Eq-X01} and \ref{Eq-Y01}. The steady-state orbits under the driving field $\bm{E}(t)=E(\cos\theta,\sin\theta)e^{-i\omega t}+c.c.$ with $\theta=0^\circ$ and $\theta=45^\circ$ are presented in (a) and (b), respectively, where the arrowheads along the trajectories denote the direction of motion. (c) Time evolution of the transverse displacement $r_\perp\left(t\right)=(\hat{\bm z}\times\hat{\bm e}_E)\cdot\bm r\left(t\right)$, where $\hat{\bm{e}}_E=\left(\cos\theta,\sin\theta\right)$ denotes the direction of the driving field. The classical electron starts at rest at the origin at $t=0$, and $T=2\pi/\omega$ denotes the driving period. The steady-state oscillations for $\theta=0^\circ$ and $\theta=45^\circ$ are offset by approximately half a period, which reflects the anti-symmetric nature of the nonlinear Hall polarization response. (d) $|\chi_{yxx}-\chi_{xyx}|$ versus damping anisotropy for different driving frequencies, with $\chi_{yxx}$ and $\chi_{xyx}$ extracted from the numerical solutions. The suppression of $|\chi_{yxx}-\chi_{xyx}|$ with decreasing driving frequency is consistent with the breakdown of Kleinman's conjecture. In our simulations, we take $m=e=\omega_0=1$, $\lambda=0.3$, $E=0.1$; in (a), (b) and (c), we set $\omega=0.5$, $\gamma_x=0.25$ and $\gamma_y=0.5$.}
    \label{fig2}
\end{figure}

\emph{Numerical simulations of the classical electron's real-time dynamics}.--- While the above analytical derivations establish a classical nonlinear Hall polarization response within our generalized Lorentz oscillator model, this framework inherently relies on perturbative approximations. To rigorously validate the classical nonlinear Hall polarization response and explore its robustness beyond the perturbative limit, we need to numerically solve the coupled nonlinear differential equations in Eqs.~\ref{Eq-X01} and \ref{Eq-Y01}. Utilizing the fourth-order Runge--Kutta method, we simulate the real-time dynamics of a classical electron, initially at rest at the origin, driven by $\bm{E}\left(t\right)=E\left(\cos\theta,\sin\theta\right)e^{-i\omega t}+c.c.$, with $\theta$ denoting the field direction angle relative to the $x$-axis. As demonstrated in the animations provided in the Supplemental Material~\cite{Supp}, the electron's initial transient motion decays rapidly due to the damping rates $\gamma_x$ and $\gamma_y$, and its trajectory converges into a stable, steady-state periodic orbit. Crucially, the nonlinear Hall polarization response is most clearly demonstrated by comparing the electron's steady-state motion under an $x$-directed drive $\bm{E}=E\left(1,0\right)e^{-i\omega t}+c.c.$  with that under a 45$^\circ$ oblique drive $\bm{E}=\frac{E}{\sqrt{2}}\left(1,1\right)e^{-i\omega t}+c.c.$~\cite{Wenyu02}, as illustrated in Fig. \ref{fig2}.

When the driving field is applied along the $x$-direction, the classical electron is forced to oscillate, with its primary motion along the $x$-axis dominated by the fundamental harmonic oscillation at the driving frequency $\omega$. As the electron moves away from the equilibrium position at the origin, the inversion-asymmetric potential distorts the primary motion, dynamically exciting a second-harmonic oscillation at $2\omega$ in the $y$-direction (Figs.~\ref{fig2}(a) and \ref{fig2}(c)). Consequently, the electron's orbit is warped into a Lissajous-like curve, as shown in Fig.~\ref{fig2}(a). However, this second order response in the transverse $y$-direction merely indicates a non-zero polarization susceptibility element $\chi_{yxx}$ permitted by broken inversion symmetry, and does not, by itself, manifest the true nonlinear Hall polarization response. To unambiguously demonstrate the genuine nonlinear Hall polarization response, we must extract its anti-symmetric feature under the exchange of the input and output indices, which is determined by the difference between $\chi_{yxx}$ and $\chi_{xyx}$~\cite{Anyuan, Wenyu02, Suyang2}.

This is precisely why the electron's motion under the 45$^\circ$ oblique drive is introduced for comparison (Figs.~\ref{fig2}(b) and~\ref{fig2}(c)). Under the 45$^\circ$ oblique drive, the electric field projects equally onto both the $x$- and $y$-axes, which generates a cross-coupled second order driving term proportional to $E_xE_y$. This allows us to directly compare the second order oscillation along the $x$-axis (governed by $\chi_{xyx}$) with the transverse second order oscillation along the $y$-axis driven by a purely $x$-directed field (governed by $\chi_{yxx}$). With $\chi_{xyx}$ and $\chi_{yxx}$ extracted individually from the steady-state motion under the $x$-directed and 45$^\circ$ oblique drives, the genuine nonlinear Hall polarization response, which arises fundamentally from $\chi_{yxx}\neq\chi_{xyx}$, is clearly demonstrated by $|\chi_{yxx}-\chi_{xyx}|$ plotted in Fig.~\ref{fig2}(d). As can be seen, $|\chi_{yxx}-\chi_{xyx}|$ grows with increasing damping anisotropy, consistent with the requisite breaking of threefold rotational symmetry, and vanishes in the DC limit $\omega\to0$, manifesting the intrinsic connection between the nonlinear Hall polarization response and the breakdown of Kleinman's conjecture~\cite{Wenyu02}.

Furthermore, our numerical simulations also confirm the transverse nature of the nonlinear Hall polarization response. As the driving field rotates within the $x$-$y$ plane, the inversion asymmetric potential continuously generates the second harmonic oscillation perpendicular to the driving field direction, as can be seen from the animations in the Supplemental Material~\cite{Supp}. This transverse nonlinear response is strongly modulated by both the direction and the frequency of the driving field, fully consistent with our perturbative results derived in Eqs.~\ref{P-2-omega} and \ref{P-0-omega}. Notably, the steady-state transverse oscillation under the $x$-directed drive exhibits an approximate half-period phase shift compared to that under the 45$^\circ$ oblique drive (compare the orange and blue curves in Fig.~\ref{fig2}(c)), which further confirms the anti-symmetric nature of the nonlinear Hall polarization response.

\emph{Discussion and outlook}.--- In this work, by solving a generalized Lorentz oscillator model in an inversion-asymmetric potential, we have demonstrated that a robust nonlinear Hall polarization response can emerge purely from classical electron dynamics. The underlying mechanism of this nonlinear Hall polarization response relies entirely on the symmetry-breaking-induced distortion of the electron's classical motion, and is therefore independent of any quantum geometric effects. 

\begin{figure}[t]
    \centering
    \includegraphics[width=\columnwidth]{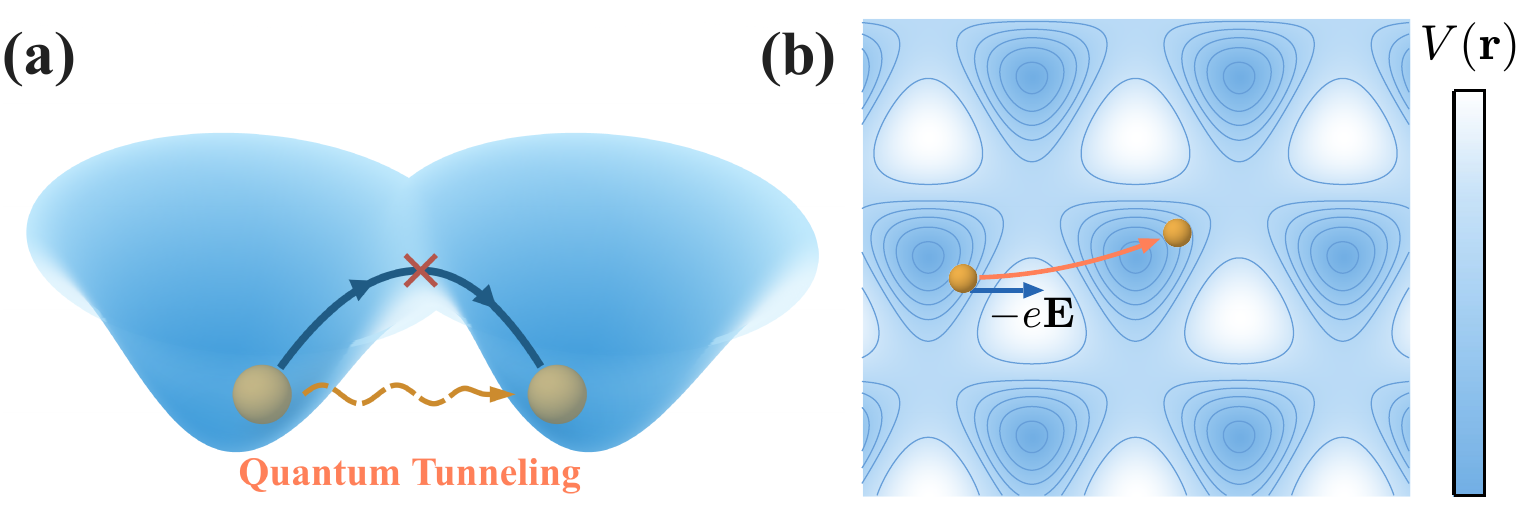}
    \caption{Hybridized classical-quantum picture of the nonlinear Hall effect. (a) For an electron bound in a quantum well, overcoming the potential barrier is classically forbidden, whereas quantum tunneling (denoted by the orange dashed wavy arrow) allows it to transfer into the neighboring well. (b) Periodic lattice potential $V\left(\bm{r}\right)$ with broken local inversion symmetry. Near each minimum, $V\left(\bm{r}\right)$ reduces to the potential in Fig.~\ref{fig1} to cubic order. Under an electric driving force $-e\bm{E}$ (denoted by the blue arrow), the electron simultaneously acquires a net transverse displacement and undergoes interwell tunneling, giving rise to a macroscopic nonlinear Hall current.}
    \label{fig3}
\end{figure}

While our derivations have primarily focused on the polarization response, the nonlinear Hall polarization current can be directly obtained via the standard constitutive relation $\bm{J}_\perp\left(2\omega\right)=-i2\omega\bm{P}_\perp\left(2\omega\right)$ (or $\bm{J}_{\textrm{L},\perp}\left(0\right)=-i\lim_{\omega_\Sigma\rightarrow0}\omega_{\Sigma}\bm{P}_{\textrm{L},\perp}\left(\omega_\Sigma\right)$). In the regime of classical physics, the electron's transverse motion remains bounded as long as its total energy is well below the critical escape energy $E_{\textrm{c}}$. However, by incorporating quantum tunneling effects, a macroscopic nonlinear Hall transport current can naturally arise from the transverse motion of these electrons, as illustrated in Figs.~\ref{fig3}(a) and~\ref{fig3}(b). Given that electrons in quantum materials are confined by periodic lattice potentials with broken local inversion symmetry (see Fig.~\ref{fig3}(b)), this hybridized classical-quantum perspective provides a compelling and intuitive physical picture, which can interpret the nonlinear Hall current response without invoking the complex quantum geometry of Bloch electrons.

Beyond offering a fresh perspective on the nonlinear Hall current response, these second order transverse dynamics of classical electrons effectively extend the nonlinear Hall response from solid-state quantum materials into the broader realm of macroscopic classical systems. This universality provides a powerful, symmetry-driven design principle for novel electronic devices, paving the way for the development of advanced electro-optic modulators, frequency doublers, and highly efficient, room-temperature terahertz rectifiers~\cite{HYang, Changgan, Agarwal2, QFu, Capolino, Silveirinha, Mario3}. Crucially, because the essential transverse motion stems exclusively from spatial symmetry breaking rather than electronic quantum properties, analogous nonlinear Hall responses can be directly engineered for classical waves in artificially structured media, such as photonic and acoustic metamaterials~\cite{Yamamoto, Ballaiche, ShuangZhang}. Consequently, this classical framework of nonlinear Hall response fundamentally broadens the scope of the effect, opening entirely new avenues for exploring transverse nonlinear responses across diverse physical disciplines.

\emph{Acknowledgements}.--- W.-Y. H thanks M. G. Silveirinha, C. T. Chan, and J. Wang for helpful discussions. W.-Y.H. acknowledges the support from the National Natural Science Foundation of China (No. 12304200, No. 12674202), the BHYJRC Program from the Ministry of Education of China (No. SPST-RC-10), the Shanghai Rising-Star Program (24QA2705400), and the start-up funding from ShanghaiTech University. T.L. gratefully acknowledges support from the Selena Sun Travel and Research Fund at Trinity College, Cambridge, for his research visit to ShanghaiTech University.

\clearpage
\newpage
	\onecolumngrid
	\vspace{0.8cm}
	\begin{center}
		
		{\large\textbf{End Matter}}\\[6pt]
		
	\end{center}
	\twocolumngrid
	
In this End Matter, we provide a detailed derivation of the perturbative method we employed to solve the generalized Lorentz oscillator model in Eqs.~\ref{Eq-X01} and \ref{Eq-Y01}. From these perturbative solutions, we derive the second order polarization susceptibilities and present the explicit tensor elements for both the SHG $\chi_{ijk}\left(2\omega;\omega,\omega\right)$ and the rectification $\chi_{ijk}\left(0;\omega,-\omega\right)$.

\emph{Perturbative approach to solve the generalized Lorentz oscillator model}.--- In the spirit of Rayleigh-Schr\"odinger perturbation theory~\cite{Boyd}, we replace the driving field $\bm{E}\left(t\right)$ in Eqs.~\ref{Eq-X01} and \ref{Eq-Y01} by $\eta\bm{E}\left(t\right)$, where $\eta$ is a dimensionless bookkeeping parameter that ranges continuously between zero and unity and will be set equal to unity at the end of the calculation. In this perturbative formalism, we expand the displacements $x\left(t\right)$ and $y\left(t\right)$ as power series in $\eta$:
\begin{align}\label{x-01-t}
x\left(t\right)=&\eta x^{\left(1\right)}\left(t\right)+\eta^2 x^{\left(2\right)}\left(t\right)+\eta^3x^{\left(3\right)}\left(t\right)+\dots,\\\label{y-01-t}
y\left(t\right)=&\eta y^{\left(1\right)}\left(t\right)+\eta^2 y^{\left(2\right)}\left(t\right)+\eta^3y^{\left(3\right)}\left(t\right)+\dots.
\end{align}
Substituting Eqs.~\ref{x-01-t} and \ref{y-01-t} into the equations of motion in Eqs.~\ref{Eq-X01} and \ref{Eq-Y01} yields
\begin{widetext}
\begin{align}\label{Eq-X-perturb-1}
\left[\ddot{x}^{\left(1\right)}+\gamma_x\dot{x}^{\left(1\right)}+\omega_0^2x^{\left(1\right)}\right]\eta+\left[\ddot{x}^{\left(2\right)}+\gamma_x\dot{x}^{\left(2\right)}+\omega_0^2x^{\left(2\right)}-\frac{6\lambda}{m}x^{\left(1\right)}\left(t\right)y^{\left(1\right)}\left(t\right)\right]\eta^2+\dots=&-\frac{e}{m}E_x\left(t\right)\eta,\\\label{Eq-Y-perturb-1}
\left[\ddot{y}^{\left(1\right)}+\gamma_y\dot{y}^{\left(1\right)}+\omega_0^2y^{\left(1\right)}\right]\eta+\left\{\ddot{y}^{\left(2\right)}+\gamma_y\dot{y}^{\left(2\right)}+\omega_0^2y^{\left(2\right)}-\frac{3\lambda}{m}\left[\left(x^{\left(1\right)}\left(t\right)\right)^2-\left(y^{\left(1\right)}\left(t\right)\right)^2\right]\right\}\eta^2+\dots=&-\frac{e}{m}E_y\left(t\right)\eta.
\end{align}
\end{widetext}
For Eqs.~\ref{Eq-X-perturb-1} and \ref{Eq-Y-perturb-1} to hold for arbitrary values of $\eta$, the coefficients of each power of $\eta$ on the left side must exactly equal the coefficients of the same power of $\eta$ on the right-hand side. Evaluating the linear order of $\eta$ terms recovers the equation of motion for the standard Lorentz oscillator model with anisotropic damping rates: 
\begin{align}\label{standard-X01}
\ddot{x}^{\left(1\right)}+\gamma_x\dot{x}^{\left(1\right)}+\omega_0^2x^{\left(1\right)}=&-\frac{e}{m}E_x\left(t\right),\\\label{standard-Y01}
\ddot{y}^{\left(1\right)}+\gamma_y\dot{y}^{\left(1\right)}+\omega_0^2y^{\left(1\right)}=&-\frac{e}{m}E_y\left(t\right).
\end{align}
Assuming a linearly polarized monochromatic driving field $\bm{E}\left(t\right)=\bm{E}e^{-i\omega t}+c.c.$, we substitute the trial solutions $x^{\left(1\right)}\left(t\right)=x_1\left(\omega\right)e^{-i\omega t}+c.c.$ and $y^{\left(1\right)}\left(t\right)=y_1\left(\omega\right)e^{-i\omega t}+c.c.$ back into Eqs.~\ref{standard-X01} and \ref{standard-Y01}. Then matching the $e^{-i\omega t}$ and $e^{i\omega t}$ terms independently yields the first order solution for the displacement $\bm{r}_1\left(\omega\right)=\left(x_1\left(\omega\right),y_1\left(\omega\right)\right)$:
\begin{align}\label{1st-x-y}
x_1\left(\omega\right)=-\frac{e}{m}\frac{E_x}{D_x\left(\omega\right)},\quad y_1\left(\omega\right)=-\frac{e}{m}\frac{E_y}{D_y\left(\omega\right)}.
\end{align}
Similarly, evaluating the $\eta^2$ terms in Eqs.~\ref{Eq-X-perturb-1} and \ref{Eq-Y-perturb-1} gives second order differential equations for $\bm{r}^{\left(2\right)}\left(t\right)$ shown in Eqs.~\ref{Eq-X02} and \ref{Eq-Y02}. Because the right-hand sides of Eqs.~\ref{Eq-X-perturb-1} and \ref{Eq-Y-perturb-1} contain no $\eta^2$ term, we move the nonlinear terms $\frac{6\lambda}{m}x^{\left(1\right)}\left(t\right)y^{\left(1\right)}\left(t\right)$ and $\frac{3\lambda}{m}\left\{\left[x^{\left(1\right)}\left(t\right)\right]^2-\left[y^{\left(1\right)}\left(t\right)\right]^2\right\}$ to the right-hand side. This reveals how the spatial symmetry breaking couples with the first order displacements and generates an effective second order driving force. Specifically, for the $x$-direction, the effective driving force contains the term
\begin{align}
x^{\left(1\right)}\left(t\right)y^{\left(1\right)}\left(t\right)=&x_1\left(\omega\right)y_1\left(\omega\right)e^{-2i\omega t}+x_1\left(\omega\right)y^\ast_1\left(\omega\right)+c.c.,
\end{align}
while for the $y$-direction, the effective force contains the terms
\begin{align}
\left[x^{\left(1\right)}\left(t\right)\right]^2=\left[x_1\left(\omega\right)\right]^2e^{-i2\omega t}+|x_1\left(\omega\right)|^2+c.c.,\\
\left[y^{\left(1\right)}\left(t\right)\right]^2=\left[y_1\left(\omega\right)\right]^2e^{-i2\omega t}+|y_1\left(\omega\right)|^2+c.c.
\end{align}
Because the effective driving force contains both second harmonic oscillation and static rectification components, it is natural to take the trial solution for the second order displacements to be
\begin{align}\label{trial-r2}
\bm{r}^{\left(2\right)}\left(t\right)=&\bm{r}_2\left(2\omega\right)e^{-i2\omega t}+\bm{r}_2^\ast\left(2\omega\right)e^{i2\omega t}+\bm{r}_2\left(0\right).
\end{align}
Substituting this ansatz (Eq.~\ref{trial-r2}) into the second order differential equations in Eqs.~\ref{Eq-X02} and \ref{Eq-Y02}, and isolating $e^{-i2\omega t}$ and time-independent terms, we arrive at
\begin{align}\label{x-2nd-003}
D_x\left(2\omega\right)x_2\left(2\omega\right)=&\frac{6\lambda}{m}x_1\left(\omega\right)y_1\left(\omega\right),\\\label{y-2nd-003}
D_y\left(2\omega\right)y_2\left(2\omega\right)=&\frac{3\lambda}{m}\left\{\left[x_1\left(\omega\right)\right]^2-\left[y_1\left(\omega\right)\right]^2\right\},
\end{align}
and
\begin{align}\label{x-0th-003}
\omega_0^2x_2\left(0\right)=&\frac{6\lambda}{m}x_1\left(\omega\right)y^\ast_1\left(\omega\right)+c.c.,\\\label{y-0th-003}
\omega_0^2y_2\left(0\right)=&\frac{6\lambda}{m}\left[|x_1\left(\omega\right)|^2-|y_1\left(\omega\right)|^2\right].
\end{align}
In this way, by substituting the first order displacement in Eq.~\ref{1st-x-y} into Eqs.~\ref{x-2nd-003}, \ref{y-2nd-003} and Eqs.~\ref{x-0th-003}, \ref{y-0th-003}, respectively, we immediately obtain the SHG displacement and rectification components shown in Eqs.~\ref{X-2nd-001}--\ref{Y-0th-001}. Notably, this iterative perturbative method is completely general and can be systematically extended to evaluate the displacement at any arbitrary order.

\emph{Polarization susceptibility calculation}.--- For a macroscopic system with an electron number density $n$, the electric polarization is given by
\begin{align}
\bm{P}\left(t\right)=-ne\bm{r}\left(t\right)=-ne\sum_{\nu=1}^\infty\bm{r}^{\left(\nu\right)}\left(t\right).
\end{align}
Substituting $\bm{r}^{\left(1\right)}\left(t\right)$ into $\bm{P}\left(t\right)$ and performing the Fourier transformation on $\bm{P}^{\left(1\right)}\left(t\right)=-ne\bm{r}^{\left(1\right)}\left(t\right)$, we can extract the linear polarization susceptibility via the constitutive relation $P^{\left(1\right)}_i\left(\omega\right)=\epsilon_0\chi_{ij}\left(\omega\right)E_{j}$, which gives
\begin{align}
\chi_{ij}\left(\omega\right)=\frac{ne^2}{\epsilon_0m}\frac{1}{D_i\left(\omega\right)}\delta_{ij}.
\end{align}
The second order polarization susceptibilities can be derived in an analogous manner. In the frequency domain, we know that the constitutive relations for SHG and rectification take the tensorial forms $P_i^{\left(2\right)}\left(2\omega\right)=\epsilon_0\chi_{ijk}\left(2\omega;\omega,\omega\right)E_jE_k$ and $P_i^{\left(2\right)}\left(0\right)=\epsilon_0\chi_{ijk}\left(0;\omega,-\omega\right)E_jE_k^\ast$, respectively. Then substituting $\bm{r}^{\left(2\right)}\left(t\right)$ into $\bm{P}\left(t\right)$, isolating $\bm{P}^{\left(2\right)}\left(t\right)=-ne\bm{r}^{\left(2\right)}\left(t\right)$ and performing the Fourier transformation, we obtain the explicit SHG susceptibility elements
\begin{align}
\chi_{xxy}\left(2\omega;\omega,\omega\right)=&-\frac{3ne^3\lambda}{\epsilon_0m^3}\frac{1}{D_x\left(2\omega\right)D_x\left(\omega\right)D_y\left(\omega\right)},\\
\chi_{yxx}\left(2\omega;\omega,\omega\right)=&-\frac{3ne^3\lambda}{\epsilon_0m^3}\frac{1}{D_y\left(2\omega\right)\left[D_x\left(\omega\right)\right]^2},\\
\chi_{yyy}\left(2\omega;\omega,\omega\right)=&\frac{3ne^3\lambda}{\epsilon_0 m^3}\frac{1}{D_y\left(2\omega\right)\left[D_y\left(\omega\right)\right]^2},
\end{align}
where $\chi_{xxy}\left(2\omega;\omega,\omega\right)=\chi_{xyx}\left(2\omega;\omega,\omega\right)$ due to intrinsic permutation symmetry. Similarly, the explicit rectification susceptibility elements are obtained to be
\begin{align}
\chi_{xxy}\left(0;\omega,-\omega\right)=&-\frac{6ne^3\lambda}{\epsilon_0m^3}\frac{1}{D_x\left(0\right)D_x\left(\omega\right)D_y\left(-\omega\right)},\\
\chi_{xyx}\left(0;\omega,-\omega\right)=&-\frac{6ne^3\lambda}{\epsilon_0m^3}\frac{1}{D_x\left(0\right)D_y\left(\omega\right)D_x\left(-\omega\right)},\\
\chi_{yxx}\left(0;\omega,-\omega\right)=&-\frac{6ne^3\lambda}{\epsilon_0m^3}\frac{1}{D_y\left(0\right)D_x\left(\omega\right)D_x\left(-\omega\right)},\\
\chi_{yyy}\left(0;\omega,-\omega\right)=&\frac{6ne^3\lambda}{\epsilon_0m^3}\frac{1}{D_y\left(0\right)D_y\left(\omega\right)D_y\left(-\omega\right)}.
\end{align}
These second order polarization susceptibilities are fully consistent with the generalized Lorentz oscillator model's C$_{1v}$ symmetry constraint~\cite{Wenyu02}, allowing us to extract the genuine nonlinear Hall polarization response via anti-symmetrization procedures detailed in the main text.


\begin{thebibliography}{99}
    \makeatletter
\providecommand \@ifxundefined [1]{%
 \@ifx{#1\undefined}
}%
\providecommand \@ifnum [1]{%
 \ifnum #1\expandafter \@firstoftwo
 \else \expandafter \@secondoftwo
 \fi
}%
\providecommand \@ifx [1]{%
 \ifx #1\expandafter \@firstoftwo
 \else \expandafter \@secondoftwo
 \fi
}%
\providecommand \natexlab [1]{#1}%
\providecommand \enquote  [1]{``#1''}%
\providecommand \bibnamefont  [1]{#1}%
\providecommand \bibfnamefont [1]{#1}%
\providecommand \citenamefont [1]{#1}%
\providecommand \href@noop [0]{\@secondoftwo}%
\providecommand \href [0]{\begingroup \@sanitize@url \@href}%
\providecommand \@href[1]{\@@startlink{#1}\@@href}%
\providecommand \@@href[1]{\endgroup#1\@@endlink}%
\providecommand \@sanitize@url [0]{\catcode `\\12\catcode `\$12\catcode
  `\&12\catcode `\#12\catcode `\^12\catcode `\_12\catcode `\%12\relax}%
\providecommand \@@startlink[1]{}%
\providecommand \@@endlink[0]{}%
\providecommand \url  [0]{\begingroup\@sanitize@url \@url }%
\providecommand \@url [1]{\endgroup\@href {#1}{\urlprefix }}%
\providecommand \urlprefix  [0]{URL }%
\providecommand \Eprint [0]{\href }%
\providecommand \doibase [0]{https://doi.org/}%
\providecommand \selectlanguage [0]{\@gobble}%
\providecommand \bibinfo  [0]{\@secondoftwo}%
\providecommand \bibfield  [0]{\@secondoftwo}%
\providecommand \translation [1]{[#1]}%
\providecommand \BibitemOpen [0]{}%
\providecommand \bibitemStop [0]{}%
\providecommand \bibitemNoStop [0]{.\EOS\space}%
\providecommand \EOS [0]{\spacefactor3000\relax}%
\providecommand \BibitemShut  [1]{\csname bibitem#1\endcsname}%
\let\auto@bib@innerbib\@empty

\bibitem{Intisodeman} I. Sodemann and L. Fu, \href{https://journals.aps.org/prl/abstract/10.1103/PhysRevLett.115.216806}{Phys. Rev. Lett. {\bf 115}, 216806 (2015)}.

\bibitem{QiongMa} Q. Ma, S.-Y. Xu, H. Shen, D. MacNeill, V. Fatemi, T.-R. Chang, A. M. Mier Valdivia, S. Wu, Z. Du, C.-H. Hsu et al., \href{https://www.nature.com/articles/s41586-018-0807-6}{Nature (London) {\bf 565}, 337 (2019)}.

\bibitem{Fai} K. Kang, T. Li, E. Sohn, J. Shan, and K. F. Mak, \href{https://www.nature.com/articles/s41563-019-0294-7}{Nat. Mater. {\bf 18}, 324 (2019)}.

\bibitem{Xie} Z. Z. Du, H.-Z. Lu, and X. C. Xie, \href{https://www.nature.com/articles/s42254-021-00359-6}{Nat. Rev. Phys. {\bf 3}, 744 (2021)}.

\bibitem{Benfatto} N. Sellati, J. Fiore, and L. Benfatto, \href{https://arxiv.org/abs/2605.27127}{arXiv: 2605.27127}.

\bibitem{Wenyu02} W.-Y. He and K. T. Law, \href{https://journals.aps.org/prb/abstract/10.1103/vkml-m2sm}{Phys. Rev. B {\bf 113}, L041110 (2026)}.

\bibitem{NPark} M. S. Okyay, S. A. Sato, K. W. Kim, B. Yan, H. Jin, and N. Park, \href{https://www.nature.com/articles/s42005-022-01086-9}{Commun. Phys. {\bf 5}, 303 (2022)}.

\bibitem{Mario2} S. Lanneb\`ere, N., Engheta, and M. G. Silveirinha, \href{https://journals.aps.org/prb/abstract/10.1103/1tyf-cjrc}{Phys. Rev. B {\bf 113}, 045158 (2026)}.

\bibitem{Liang} H. Isobe, S.-Y. Xu, and L. Fu, \href{https://www.science.org/doi/10.1126/sciadv.aay2497}{Sci. Adv. {\bf 6}, eaay2497 (2020)}.

\bibitem{Liang02} Y. Zhang and L. Fu, \href{https://www.pnas.org/doi/full/10.1073/pnas.2100736118}{Proc. Natl. Acad. Sci. U.S.A. {\bf 118}, e2100736118 (2021)}.

\bibitem{Liang03} Y. Onishi and L. Fu, \href{https://journals.aps.org/prb/abstract/10.1103/PhysRevB.110.075122}{Phys. Rev. B {\bf 110}, 075122 (2024)}.

\bibitem{HuaJiang} R.-C. Xiao, D.-F. Shao, Z.-Q. Zhang, and H. Jiang, \href{https://journals.aps.org/prapplied/abstract/10.1103/PhysRevApplied.13.044014}{Phys. Rev. Applied {\bf 13}, 044014 (2020)}.

\bibitem{Shiraishi} T. Nishijima, T. Watanabe, H. Sekiguchi, Y. Ando, E. Shigematsu, R. Ohshima, S. Kuroda, and M. Shiraishi, \href{https://pubs.acs.org/nalefd/article/23/6/2247/312206/Ferroic-Berry-Curvature-Dipole-in-a-Topological}{Nano Lett. {\bf 23}, 2247 (2023)}.

\bibitem{Lindenberg} J. Xiao, Y. Wang, H. Wang, C. Pemmaraju, S. Wang, P. Muscher, E. J. Sie, C. M. Nyby, T. P. Devereaux, X. Qian, X. Zhang, and A. M. Lindenberg, \href{https://www.nature.com/articles/s41567-020-0947-0}{Nat. Phys. {\bf 16}, 1028 (2020)}.

\bibitem{QianNiu} Y. Gao, S. A. Yang, and Q. Niu, \href{https://journals.aps.org/prl/abstract/10.1103/PhysRevLett.112.166601}{Phys. Rev. Lett. {\bf 112}, 166601 (2014)}.

\bibitem{DXiao} C. Wang, Y. Gao, and D. Xiao, \href{https://journals.aps.org/prl/abstract/10.1103/PhysRevLett.127.277201}{Phys. Rev. Lett. {\bf 127}, 277201 (2021)}.

\bibitem{SAYang} H. Liu, J. Zhao, Y.-X. Huang, W. Wu, X.-L. Sheng, C. Xiao, and S. A. Yang, \href{https://journals.aps.org/prl/abstract/10.1103/PhysRevLett.127.277202}{Phys. Rev. Lett. {\bf 127}, 277202 (2021)}.

\bibitem{Agarwal} K. Das, S. Lahiri, R. B. Atencia, D. Culcer, and A. Agarwal, \href{https://journals.aps.org/prb/abstract/10.1103/PhysRevB.108.L201405}{Phys. Rev. B {\bf 108}, L201405 (2023)}.

\bibitem{Binghai} D. Kaplan, T. Holder, and B. Yan, \href{https://journals.aps.org/prl/abstract/10.1103/PhysRevLett.132.026301}{Phys. Rev. Lett. {\bf 132}, 026301 (2024)}.

\bibitem{Wenyu01} Z. Zhang, X.-Z. Li, and W.-Y. He, \href{https://journals.aps.org/prresearch/abstract/10.1103/42zw-rs43}{Phys. Rev. Research {\bf 7}, L042064 (2025)}.

\bibitem{Schnyder} Y. Ulrich, J. Mitscherling, L. Classen, and A. P. Schnyder, \href{https://journals.aps.org/prb/abstract/10.1103/4z8z-4kch}{Phys. Rev. B {\bf 113}, L201107 (2026)}.

\bibitem{HYang} D. Kumar, C.-H. Hsu, R. Sharma, T.-R. Chang, P. Yu, J. Wang, G. Eda, G. Liang, and H. Yang, \href{https://www.nature.com/articles/s41565-020-00839-3}{Nat. Nanotechnol. {\bf 16}, 421 (2021)}.

\bibitem{Yugui} J. Duan, Y. Jian, Y. Gao, H. Peng, J. Zhong, Q. Feng, J. Mao, and Y. Yao, \href{https://journals.aps.org/prl/abstract/10.1103/PhysRevLett.129.186801}{Phys. Rev. Lett. {\bf 129}, 186801 (2022)}.

\bibitem{Meizhen} M. Huang, Z. Wu, J. Hu, X. Cai, E. Li, L. An et al., \href{https://doi.org/10.1093/nsr/nwac232}{Natl. Sci. Rev. {\bf 10}, nwac232 (2023)}.

\bibitem{ZMao} L. Min, H. Tan, Z. Xie, L. Miao, R. Zhang, S. H. Lee, V. Gopalan, C.-X. Liu, N. Alem, B. Yan, and Z. Mao, \href{https://www.nature.com/articles/s41467-023-35989-0}{Nat. Commun. {\bf 14}, 364 (2023)}.

\bibitem{NingWang} M. Huang, Z. Wu, X. Zhang, X. Feng, Z. Zhou, S. Wang, Y. Chen, C. Cheng, K. Sun et al., \href{https://journals.aps.org/prl/abstract/10.1103/PhysRevLett.131.066301}{Phys. Rev. Lett. {\bf 131}, 066301 (2023)}.

\bibitem{Changgan} B. Cheng, Y. Gao, Z. Zheng, S. Chen, Z. Liu, L. Zhang, Q. Zhu, H. Li, L. Li, and C. Zeng, \href{https://www.nature.com/articles/s41467-024-49706-y}{Nat. Commun. {\bf 15}, 5513 (2024)}.

\bibitem{Makushko} P. Makushko, S. Kovalev, Y. Zabila, I. Ilyakov, A. Ponomaryov, A. Arshad, G. L. Prajapati, T. V. de Oliveira, J.-C. Deinert, P. Chekhonin et al., \href{https://www.nature.com/articles/s41928-024-01118-y}{Nat. Electron. {\bf 7}, 207 (2024)}.

\bibitem{Loh} T. Ma, H. Chen, K. Yananose, X. Zhou, L. Wang, R. Li, Z. Zhu, Z. Wu, Q.-H. Xu, J. Yu, C. W. Qiu, A. Stroppa, and K. P. Loh, \href{https://www.nature.com/articles/s41467-022-33201-3}{Nat. Commun. {\bf 13}, 5465 (2022)}.

\bibitem{Anyuan} A. Gao, Y.-F. Liu, J.-X. Qiu, B. Ghosh, T. V. Trevisan, Y. Onishi, C. Hu, T. Qian, H.-J. Tien, S.-W. Chen et al., \href{https://www.science.org/doi/10.1126/science.adf1506}{Science {\bf 381}, 181 (2023)}.

\bibitem{NWang} N. Wang, D. Kaplan, Z. Zhang, T. Holder, N. Cao, A. Wang, X. Zhou, F. Zhou, Z. Jiang, C. Zhang et al., \href{https://www.nature.com/articles/s41586-023-06363-3}{Nature (London) {\bf 621}, 487 (2023)}.

\bibitem{Pablo} S.-Y. Xu, Q. Ma, H. Shen, V. Fatemi, S. Wu, T.-R. Chang, G. Chang, A. M. Mier Valdivia et al., \href{https://www.nature.com/articles/s41567-018-0189-6}{Nat. Phys. {\bf 14}, 900 (2018)}.

\bibitem{ZhiminLiao} X.-G. Ye, H. Liu, P.-F. Zhu, W.-Z. Xu, S. A. Yang, N. Shang, K. Liu, and Z.-M. Liao, \href{https://journals.aps.org/prl/abstract/10.1103/PhysRevLett.130.016301}{Phys. Rev. Lett. {\bf 130}, 016301 (2023)}.

\bibitem{JieunLee} J. Son, K.-H. Kim, Y. H. Ahn, H.-W. Lee, and J. Lee, \href{https://journals.aps.org/prl/abstract/10.1103/PhysRevLett.123.036806}{Phys. Rev. Lett. {\bf 123}, 036806 (2019)}.

\bibitem{Deshmukh} S. Sinha, P. C. Adak, A. Chakraborty, K. Das, K. Debnath et al., \href{https://www.nature.com/articles/s41567-022-01606-y}{Nat. Phys. {\bf 18}, 765 (2022)}.

\bibitem{HongtaoYuan} S. Duan, F. Qin, P. Chen, X. Yang, C. Qiu, J. Huang, G. Liu, Z. Li, X. Bi, F. Meng, X. Xi, J. Yao, T. Ideue, B. Lian, Y. Iwasa, and H. Yuan, \href{https://www.nature.com/articles/s41565-023-01417-z}{Nat. Nanotechnol. {\bf 18}, 867 (2023)}.

\bibitem{LiangWu} Z. Ni, K. Wang, Y. Zhang, O. Pozo, B. Xu, X. Han, K. Manna, J. Paglione, C. Felser, A. G. Grushin, F. de Juan, E. J. Mele, and L. Wu, \href{https://www.nature.com/articles/s41467-020-20408-5}{Nat. Commun. {\bf 12}, 154 (2021)}.

\bibitem{Soavi} N. Tornow, P. Herrmann, C. Schneider, F. Evers, J. Wilhelm, and G. Soavi, \href{https://www.nature.com/articles/s41566-026-02025-8}{Nat. Photon. (2026)}.

\bibitem{HaizhouLu} Z. Z. Du, C. M. Wang, H.-P. Sun, H.-Z. Lu, and X. C. Xie, \href{https://doi.org/10.1038/s41467-021-25273-4}{Nat. Commun. {\bf 12}, 5038 (2021)}.

\bibitem{Nandy} S. Nandy and I. Sodemann, \href{https://journals.aps.org/prb/abstract/10.1103/PhysRevB.100.195117}{Phys. Rev. B {\bf 100}, 195117 (2019)}.

\bibitem{Lorentz} H. A. Lorentz, \emph{The Theory of Electrons}, 2nd ed. (Dover, New York, 1952).

\bibitem{Boyd} R. W. Boyd, \emph{Nonlinear Optics}, 4th ed. (Academic Press, New York, 2020).

\bibitem{Souza} S. S. Tsirkin and I. Souza, \href{https://scipost.org/10.21468/SciPostPhysCore.5.3.039}{SciPost Phys. Core {\bf 5}, 039 (2022)}.

\bibitem{Supp} See Supplemental Material for 1) an animation of the classical electron's motion under an $x$-directed drive $\bm{E}=2E\left(1,0\right)\cos\omega t$; 2) the evolution of the steady-state motion as the driving field rotates within the plane.

\bibitem{Suyang2} Y.-F. Liu, J. Liu, T. Qian, H. C. Li, T. Huang et al., \href{https://doi.org/10.1103/8v68-9bkd}{Phys. Rev. B {\bf 114}, 235407 (2026)}.

\bibitem{Agarwal2} M. Maneesh Kumar, S. Sarkar, and A. Agarwal, \href{https://doi.org/10.1103/PhysRevB.110.125401}{Phys. Rev. B {\bf 110}, 125401 (2024)}.

\bibitem{QFu} Q. Fu, X. Cong, X. Xu, S. Zhu, X. Zhao, S. Liu, B. Yao, M. Xu, Y. Deng, C. Zhu, X. Wang, L. Kang, Q. Zeng, M.-L. Lin, X. Wang, B. Tang, J. Yang et al., \href{https://advanced.onlinelibrary.wiley.com/doi/full/10.1002/adma.202306330}{Adv. Mater. {\bf 35}, 2306330 (2023)}.

\bibitem{Capolino} M. Eslami, A. Hakimi, L. A. Jauregui, and F. Capolino, \href{https://doi.org/10.1103/btgp-rj5h}{Phys. Rev. B {\bf 113}, 195202 (2026)}.

\bibitem{Silveirinha} S. Lanneb\`ere, T. G. Rappoport, T. A. Morgado, I. Souza, and M. G. Silveirinha, \href{https://doi.org/10.1103/h98t-5lcl}{Phys. Rev. B {\bf 114}, 185123 (2026)}.

\bibitem{Mario3} S. Lanneb\`ere, D. E. Fernandes, T. A. Morgado, and M. G. Silveirinha, \href{https://journals.aps.org/prl/abstract/10.1103/PhysRevLett.128.013902l}{Phys. Rev. Lett. {\bf 128}, 013902 (2022)}.

\bibitem{Yamamoto} K. Akiba and N. Yamamoto, \href{https://arxiv.org/abs/2604.27751}{arXiv: 2604.27751}.

\bibitem{Ballaiche} W. Luo, J. Ji, P. Chen, Y. Xu, L. Zhang, H. Xiang, and L. Bellaiche, \href{https://doi.org/10.1103/PhysRevB.107.L241107}{Phys. Rev. B {\bf 107}, L241107 (2023)}.

\bibitem{ShuangZhang} Q. Mo, R. Zheng, C. Lu, X. Huang, Z. Liu, and S. Zhang, \href{https://journals.aps.org/prl/abstract/10.1103/PhysRevLett.134.116604}{Phys. Rev. Lett. {\bf 134}, 116604 (2025)}.

\end{thebibliography}
\end{document}